\documentclass[aps,prb,reprint,amsmath,amssymb,nofootinbib,longbibliography,superscriptaddress,floatfix]{revtex4-2}
\usepackage{graphicx,bm,xcolor}
\definecolor{links}{RGB}{17,67,104}
\usepackage[colorlinks=true,linkcolor=links,citecolor=links,urlcolor=links]{hyperref}
\hypersetup{pdftitle={Spin-fluctuation pairing in compressed MnB4},pdfauthor={S. Chen, Y. Sun, V. Antropov}}
\newcommand{\mn}{MnB$_4$}
\newcommand{\crb}{CrB$_4$}
\newcommand{\q}{\mathbf{q}}
\newcommand{\kk}{\mathbf{k}}
\newcommand{\eV}{\mathrm{eV}}
\newcommand{\bchi}{\boldsymbol{\chi}}
\newcommand{\bM}{\mathbf{M}}
\newcommand{\tc}{T_{\mathrm c}}
\newcommand{\ic}{I_{\mathrm c}}
\newcommand{\cube}{\mathcal{C}}
\newcommand{\ps}{\mathbf{p}}
\newcommand{\matP}{\mathbf{P}}
\newcommand{\scf}{\mathrm{sc}}
\newcommand{\lph}{\lambda_{\mathrm{ph}}}
\begin{document}
\title{Weak pairing from altermagnetic spin fluctuations in compressed \texorpdfstring{\mn}{MnB4}}
\author{Shiya Chen}
\affiliation{Department of Physics, Xiamen University, Xiamen 361005, China}
\author{Yang Sun}
\affiliation{Department of Physics, Xiamen University, Xiamen 361005, China}
\author{Vladimir Antropov}
\affiliation{Department of Physics and Astronomy, Iowa State University, Ames, IA 50011, USA}
\affiliation{Ames National Laboratory, Ames, Iowa 50011, USA}

\begin{abstract}
Superconductivity of \mn{} under pressure, and a possible superconducting state of \crb{} at ambient pressure, have been attributed to altermagnetic spin fluctuations. These proposals identify the favored gap symmetry for an interaction whose strength is left open. We estimate this strength for \mn{}. The spin susceptibility of the four Mn sites is calculated from the nonmagnetic band structure, the local spin interaction is fixed by the self-consistent response to a staggered field, and the linearized gap equation is solved with the momentum and frequency dependence of the interaction. At 14~K the leading eigenvalue is 0.02 for the relaxed structure and 0.12 for a structure with a longer Mn--Mn bond, for which the electron--phonon interaction alone has been reported to account for the measured transition temperature. A superconducting transition at 14~K by this mechanism would require an interaction within about 1\% of the value at which the paramagnetic state becomes unstable. The staggered static response at the zone center comes mostly from interband transitions above 1~eV. The low-energy fluctuations near the zone center are predominantly in phase on the two Mn dimers and oppose the sign-changing singlet gap. Spin fluctuations alone therefore do not explain the superconductivity of \mn{}. We indicate which parts of this test remain to be made for \crb{}.
\end{abstract}
\maketitle

\section{Introduction}
Manganese tetraboride has a monoclinic $P2_1/c$ structure in which the Mn atoms form chains with alternating short and long Mn--Mn distances~\cite{gou}. Under pressure it becomes superconducting above about 30~GPa, and the onset temperature $\tc$ reaches 14.2~K at the highest pressures, near 150~GPa~\cite{xiang}. Calculations of the electron--phonon interaction gave $\tc<1$~K~\cite{xiang,radevych}, which led to proposals of magnetic pairing.

Radevych \textit{et al.}~\cite{radevych} compared the magnetic arrangements of \mn{} that keep the primitive cell, which contains two Mn dimers. In their calculations with a Hubbard $U$, the arrangement with parallel moments within each dimer and antiparallel moments on the two dimers has the lowest energy of these, and at 158~GPa it becomes stable for $U\approx3.5$~eV. This arrangement has no net moment and the symmetry of a collinear altermagnet~\cite{roig}. With an antiferromagnetic exchange $J$ between neighboring dimers in a two-orbital model, they found an extended $s$ gap to be favored over a $d$ gap. Qiao \textit{et al.}~\cite{qiao} applied the same reasoning to orthorhombic \crb{} at ambient pressure, whose cell contains two Cr atoms~\cite{niu}. They obtained a staggered state for an effective $U$ above 3~eV, a weak electron--phonon coupling, a bare staggered susceptibility at zero wave vector about twice the uniform one, and a leading even-parity singlet solution of a static gap equation. In that equation the coupling $g$ of the electrons to the staggered mode and its Stoner enhancement are parameters. Both studies build on the model result that altermagnetic fluctuations favor singlet pairing between the two magnetic sites of the cell~\cite{wu}.

These calculations determine which gap symmetry is preferred for a given interaction. The pairing eigenvalues are proportional to $J$ or to $g^2$, and neither study fixes these quantities or the distance from the magnetic instability. Whether the mechanism can produce a $\tc$ of order 10~K is therefore open. The question has become more pressing since Wang \textit{et al.}~\cite{wang} found that the electron--phonon coupling of \mn{} depends strongly on the short Mn--Mn distance $d$. For values of $d$ within the uncertainty of the diffraction refinement, phonons alone give transition temperatures close to the measured ones at high pressure.

Here we estimate the strength of spin-fluctuation pairing in \mn{} without an adjustable interaction. We calculate the frequency-dependent spin susceptibility of the four Mn sites from the nonmagnetic band structure, determine the local spin interaction from the self-consistent response of the same density functional to a staggered field, and solve the linearized gap equation in the four representations of the point group. We then examine why the resulting eigenvalue is small and how close to the magnetic instability the system would have to be for a transition.

\section{Method}
\subsection{Structures}
We use the $P2_1/c$ cell of Ref.~\onlinecite{radevych}, with $a=4.97$, $b=4.99$, $c=4.93$~\AA{} and $\beta=116^\circ$. Its volume is $V=5.495$~\AA$^3$ per atom. Relaxation of the internal coordinates in the Perdew--Burke--Ernzerhof (PBE) approximation~\cite{pbe} gives $d=2.401$~\AA{} and a long Mn--Mn distance of 2.847~\AA. For this cell, labeled 158~GPa in Ref.~\onlinecite{radevych}, PBE gives a pressure of 125~GPa. We therefore specify structures by $V$.

A second structure has $V=5.890$~\AA$^3$ per atom, obtained by uniform scaling of the lattice vectors, and $d=2.548$~\AA, obtained by displacing the two Mn atoms of each dimer along their bond with the B fractional coordinates fixed. These are the volume and bond length for which Ref.~\onlinecite{wang} reports an electron--phonon coupling constant $\lph=0.63$ and an Allen--Dynes estimate of 14.3~K, compared with a measured $\tc$ of 11.4~K at this volume. The B positions and the cell shape of that structure are not reproduced. Two intermediate structures, with $d=2.470$~\AA{} at the smaller volume and $d=2.510$~\AA{} at the larger one, are used to follow the dependence on $d$. Only the first structure is relaxed.

\subsection{Spin susceptibility and interaction}
We label the Mn atoms so that the inversion partners $(1,2)$ and $(3,4)$ form the two dimers. The in-phase and staggered polarizations of the dimers are
\begin{equation}
 F=\tfrac12(+,+,+,+),\qquad A=\tfrac12(+,+,-,-).
\label{patterns}
\end{equation}
At the zone center $\Gamma$, $A$ is the altermagnetic pattern. The two remaining combinations reverse the moment within a dimer. For $\q\neq0$ the component of pattern $s$ on site $a$ is $p_{s,a}(\q)=s_a\exp(2\pi i\q\cdot\mathbf{r}_{d,a})$, where $\mathbf{r}_{d,a}$ is the center of the dimer that contains atom $a$. The projected response is $\chi_s=\ps_s^\dagger\bchi\ps_s$.

The spin field acts on the L\"owdin-orthogonalized Mn $3d$ orbitals. With $C_{a\ell i}$ the amplitude of orbital $\ell$ on site $a$ in the Kohn--Sham state $i=(n,\kk)$, the matrix element between $i$ and $j=(m,\kk+\q)$ is
\begin{equation}
 M_{a,ij}=\sum_{\ell=1}^{5} C_{a\ell i}^* C_{a\ell j},
 \label{vertex}
\end{equation}
and the bare response for one spin-flip channel is
\begin{equation}
 \chi^0_{ab}(\q,z)=\frac{1}{N_k}\sum_{\kk nm}
 M_{a,ij} M^*_{b,ij}\frac{f_i-f_j}{\xi_j-\xi_i-z}.
 \label{chi}
\end{equation}
Here $\xi_i$ is the band energy measured from the chemical potential, $f_i$ is the Fermi occupation, and $N_k$ is the number of wave vectors. Susceptibilities are given in $\eV^{-1}$, without a factor $\mu_B^2$. In the static limit the equal-energy terms of Eq.~\eqref{chi} reduce to $-f'_i$. We refer to them as the Fermi-surface term.

To determine the interaction, we apply the potentials $\mp\sigma_a h$ to the up and down states on each Mn site in a self-consistent calculation, with $\sigma_a=2s_a$. From the induced moments $m_a=n_{a\uparrow}-n_{a\downarrow}$ we obtain
\begin{equation}
 \chi_s^{\scf}=\frac{1}{8h}\sum_a \sigma_a m_a,\qquad
 I_s=\frac{1}{\chi_s^0(\Gamma,0)}-\frac{1}{\chi_s^{\scf}} .
 \label{field}
\end{equation}
Both terms use the same mesh, occupation function, and Mn projectors. No Hubbard or Hund interaction is added to PBE. We use $I=I_A$ on each Mn site in the random phase approximation (RPA),
\begin{equation}
 \bchi(\q,z)=[\mathbf{1}-I\bchi^0(\q,z)]^{-1}\bchi^0(\q,z).
 \label{rpa}
\end{equation}
The paramagnetic state becomes unstable at $\ic=[\max_{\q}\chi^0_{\rm max}(\q,0)]^{-1}$, where $\chi^0_{\rm max}$ is the largest eigenvalue of the $4\times4$ matrix.

\subsection{Gap equation}
For the pairing interaction we take the spin part of the fluctuation-exchange interaction~\cite{graser,schrodi}. Without spin--orbit coupling the three spin components are equivalent. For a boson frequency $\nu$,
\begin{equation}
 L_{ij}(\nu)=\tfrac32 I^2\bM_{ij}^{\dagger}\bchi(\q,i\nu)\bM_{ij},
 \label{L}
\end{equation}
where $\bM_{ij}$ is the four-component vector of Eq.~\eqref{vertex}. The singlet and triplet interactions are $L_{ij}$ and $-L_{ij}/3$. The singlet interaction is repulsive and can favor pairing only if the gap has opposite signs on states that it connects strongly~\cite{scalapino}.

We pair time-reversed states in the same band and allow a pair to scatter into any other band. With $t=k_BT$, $\omega_p=(2p+1)\pi t$, and $L^\mp=L_{ij}(\omega_p\mp\omega_m)$, the renormalization factor $Z$ and the even-frequency anomalous self-energy $\Phi$ obey
\begin{align}
 Z_{ip}&=1+\frac{t}{N_k\omega_p}\sum_j\sum_{m\geq0}
 (L^--L^+)\omega_m Z_{jm}D_{jm},\label{Z}\\
 \lambda\Phi_{ip}&=\frac{c\,t}{N_k}\sum_j\sum_{m\geq0}
 (L^-+L^+)D_{jm}\Phi_{jm},\label{gap}
\end{align}
with $c=-1$ for singlets and $c=1/3$ for triplets. The pair propagator $D_{jm}$ is the average of $[(\omega_m Z_{jm})^2+\xi^2]^{-1}$ over a Gaussian distribution of $\xi$ with standard deviation 25~meV centered at $\xi_j$. The transition occurs when the largest eigenvalue $\lambda(T)$ reaches unity. The eigenvalue is not a coupling constant, and it cannot be added to $\lph$.

To identify the scattering processes that determine $\lambda$, we write Eq.~\eqref{gap} in symmetric form with the normalized vector $\psi_{ip}\propto\Phi_{ip}(tD_{ip}/N_k)^{1/2}$ and kernel $\mathcal{K}$. For a set of processes $\mathcal{S}$ we retain their terms and evaluate
\begin{equation}
 \delta\lambda_{\mathcal{S}}=\langle\psi|\mathcal{K}_{\mathcal{S}}|\psi\rangle .
 \label{delta}
\end{equation}
The contributions of disjoint sets add to $\lambda$. To separate the two dimer patterns we replace $\bchi$ in Eq.~\eqref{L} by $\matP_s\bchi\matP_s$, with $\matP_s=\ps_s\ps_s^\dagger$, inside the region $\cube$ defined by $|q_\alpha|\le1/6$ for each reciprocal coordinate.

\subsection{Numerical details}
The band structures were calculated with Quantum ESPRESSO~\cite{qe} and GBRV ultrasoft pseudopotentials~\cite{gbrv}, with plane-wave cutoffs of 40 and 320~Ry for wave functions and density. We retained 96 bands for the 108 valence electrons of the cell and neglected spin--orbit coupling. Equation~\eqref{chi} was evaluated on shifted $N^3$ electron meshes with matching transfer meshes for $N=6$, 8, and 12, with an occupation width of 25~meV. The field calculations used a shifted $4^3$ mesh. The gap equation includes pair states with $|\xi|<0.5$~eV and fermion frequencies up to 6~eV. The response was calculated at zero and 100 logarithmically spaced imaginary frequencies and held fixed as the temperature in Eqs.~\eqref{Z} and \eqref{gap} was varied.

\section{Results}
\subsection{Static response and interaction}
\begin{figure}[t]
 \centering
 \includegraphics[width=\columnwidth]{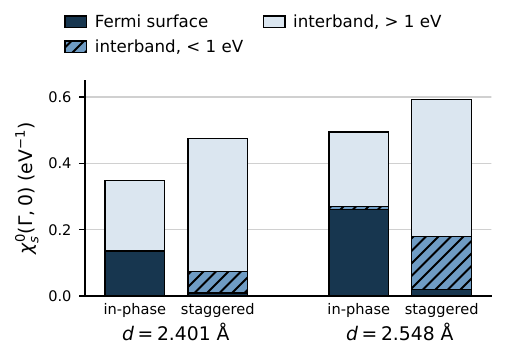}
 \caption{Bare static susceptibility of the Mn dimers at $\Gamma$ for the in-phase ($F$) and staggered ($A$) patterns of Eq.~\eqref{patterns}. Each bar is divided into the Fermi-surface term and the contributions of interband transitions with excitation energies below and above 1~eV. The staggered response is the larger one, but its Fermi-surface term is small.}
 \label{fig:static}
\end{figure}

Figure~\ref{fig:static} shows the bare static susceptibility at $\Gamma$ for the two dimer patterns. In the relaxed structure the staggered response, $\chi_A^0=0.475~\eV^{-1}$, exceeds the in-phase response, $\chi_F^0=0.349~\eV^{-1}$, by 36\%. This is consistent with the preference for the altermagnetic arrangement in the calculations with $U$~\cite{radevych}. The two responses have different origins. The Fermi-surface term contributes $0.134~\eV^{-1}$ to $\chi_F^0$ and only $0.009~\eV^{-1}$ to $\chi_A^0$. Transitions with excitation energies above 1~eV supply 85\% of $\chi_A^0$.

The spin matrix elements explain the difference. If a Bloch state has equal Mn weight on the two dimers, its diagonal matrix element of the staggered field vanishes, whereas the two weights add for the in-phase field. A transition between different bands can have a large staggered matrix element even when both diagonal elements vanish. In the two-orbital model of Ref.~\onlinecite{radevych}, $H=\xi_0\tau_0+\epsilon_x\tau_x+\epsilon_z\tau_z$ with Pauli matrices $\tau_i$ acting on the dimers, the squared diagonal element of the staggered vertex $\tau_z$ is smaller than that of the in-phase vertex by the factor $\epsilon_z^2/(\epsilon_x^2+\epsilon_z^2)$. The hopping amplitudes of that model are 0.67 and 0.38~eV in $\epsilon_x$ and at most 0.013~eV in $\epsilon_z$.

For the longer bond at the larger volume, $\chi_A^0$ rises to $0.592~\eV^{-1}$, of which 3.5\% is the Fermi-surface term, and $\chi_F^0$ rises to $0.494~\eV^{-1}$, mainly through its Fermi-surface term of $0.262~\eV^{-1}$. The low-energy fluctuations near the zone center are accordingly dominated by the in-phase pattern. In the RPA absorption at 20~meV, averaged over the 26 momenta adjacent to $\Gamma$ on the $12^3$ mesh with a broadening of 10~meV, the in-phase component is four times the staggered one for the relaxed structure and three times for the longer bond.

The largest eigenvalue of $\bchi^0(\q,0)$ does not occur at $\Gamma$. On the $12^3$ mesh it lies at $\q=\pm(1/6,0,1/6)$ for $d=2.401$~\AA{} and at $\pm(5/12,0,1/12)$ for $d=2.548$~\AA{}, in reciprocal lattice units. The maxima of 0.489 and $0.660~\eV^{-1}$ give $\ic=2.044$ and 1.515~eV. A staggered field of 10~meV induces $0.0202\,\mu_B$ per Mn in the relaxed structure, and doubling the field doubles the moment. Equation~\eqref{field} then gives $I_A=1.135$~eV, or $I/\ic=0.56$. For the longer bond $I_A=1.189$~eV and $I/\ic=0.79$. Within PBE both structures are thus inside the paramagnetic region, and the first instability would occur at a finite wave vector.

\subsection{Pairing eigenvalue}
\begin{table}[tb]
\caption{Interaction and leading eigenvalue of Eq.~\eqref{gap} at 14~K for the structures studied. $V$ is in \AA$^3$ per atom, $d$ in \AA{}, and $I$ in eV. The ratio $I/\ic$ refers to the $8^3$ mesh. The last two columns give $\lambda$ for the $8^3$ and $12^3$ meshes. Dashes mark structures studied only on the $8^3$ mesh.}
\label{tab:structure}
\begin{ruledtabular}
\begin{tabular}{cccccc}
$V$& $d$ & $I$ & $I/\ic$ & $\lambda$ ($8^3$)& $\lambda$ ($12^3$)\\ \hline
5.495&2.401&1.135&0.553&0.023&0.022\\
5.495&2.470&1.171&0.668&0.070&---\\
5.890&2.510&1.155&0.699&0.106&---\\
5.890&2.548&1.189&0.803&0.153&0.122\\
\end{tabular}
\end{ruledtabular}
\end{table}

\begin{figure}[t]
\centering
\includegraphics[width=\columnwidth]{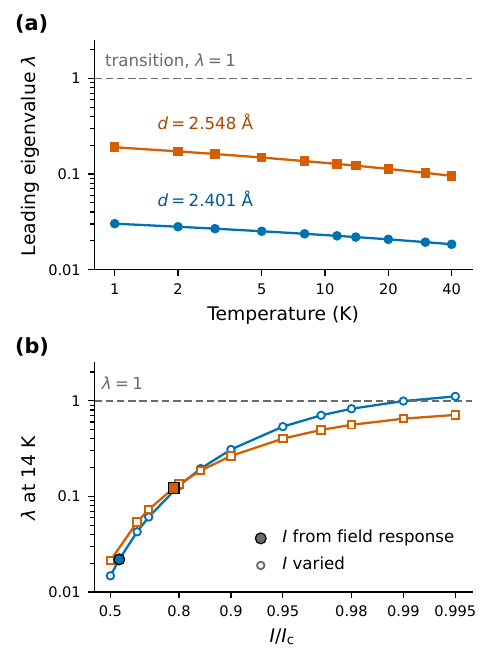}
\caption{Leading eigenvalue of the gap equation on the $12^3$ mesh for the two structures. (a) Temperature dependence for the interaction obtained from the staggered-field response. (b) Dependence at 14~K on the distance of the interaction from the magnetic instability at $\ic$. Filled symbols mark the field-derived interaction. For the open symbols $I$ was varied in both the susceptibility and the vertices. The dashed line marks $\lambda=1$, the condition for a transition. Lines join the calculated points.}
\label{fig:lambda}
\end{figure}

For both structures the leading solution on the $12^3$ mesh belongs to the fully symmetric singlet representation $A_g$. A gap of this symmetry can change sign between states that are not related by symmetry. At 14~K the eigenvalue is 0.022 for $d=2.401$~\AA{} and 0.122 for $d=2.548$~\AA{} (Table~\ref{tab:structure}). It increases slowly on cooling [Fig.~\ref{fig:lambda}(a)]. At 1~K it is 0.030 and 0.191. At 11.4~K, the transition temperature measured at the larger volume~\cite{wang}, $\lambda=0.128$ for the longer bond. Spin fluctuations with the PBE interaction therefore do not produce a transition at any temperature of interest.

The absolute values depend on the momentum mesh. For $d=2.548$~\AA{} the eigenvalues on the $6^3$, $8^3$, and $12^3$ meshes are 0.097, 0.153, and 0.122. Changing the integration method, the smearing widths, the energy window, or the mesh of the field calculation moves the $12^3$ value between 0.12 and 0.15. For the relaxed structure all these variations stay between 0.019 and 0.026. Lengthening the short bond at fixed volume brings the system closer to the magnetic instability and increases $\lambda$ (Table~\ref{tab:structure}). At the smaller volume a displacement of 0.035~\AA{} per Mn atom triples the eigenvalue. The magnetic pairing strength thus grows in the same direction as the electron--phonon coupling~\cite{wang}, but it stays far below unity.

\subsection{Origin of the small eigenvalue}
\begin{table}[tb]
\caption{Contributions $\delta\lambda$ of Eq.~\eqref{delta} to the $A_g$ eigenvalue at 14~K on the $12^3$ mesh. The two blocks partition the same eigenvalue by momentum transfer and dimer pattern, and by the bands of the initial and final pairs. The region $\cube$ is $|q_\alpha|\le1/6$. Sums may differ in the last digit because of rounding.}
\label{tab:sign}
\begin{ruledtabular}
\begin{tabular}{lrr}
Process & $d=2.401$~\AA & $d=2.548$~\AA \\ \hline
Staggered ($A$) in $\cube$ & $+0.0097$ & $+0.0403$\\
In-phase ($F$) in $\cube$ & $-0.0239$ & $-0.0868$\\
Other terms in $\cube$ & $-0.0008$ & $-0.0037$\\
Outside $\cube$ & $+0.0368$ & $+0.1724$\\ \hline
Within one band & $-0.0231$ & $-0.4945$\\
Between bands 54 and 55 & $+0.0384$ & $+0.6082$\\
Other interband processes & $+0.0065$ & $+0.0086$\\ \hline
Full eigenvalue & $0.0219$ & $0.1223$\\
\end{tabular}
\end{ruledtabular}
\end{table}

\begin{figure}[t]
\centering
\includegraphics[width=\columnwidth]{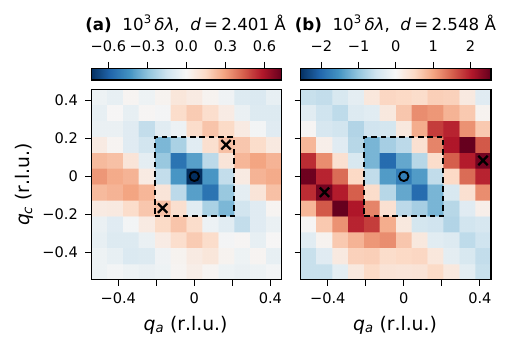}
\caption{Contribution of each momentum transfer $\q=(q_a,0,q_c)$ to the leading $A_g$ eigenvalue at 14~K, summed over bands and frequencies, for (a) $d=2.401$~\AA{} and (b) $d=2.548$~\AA{}. Positive values increase $\lambda$. Each pixel is one momentum of the $12^3$ mesh. The circle marks $\Gamma$, the crosses mark the maxima of the static bare susceptibility, and the dashed square is the cut through the region $\cube$ of Table~\ref{tab:sign}. The color scales of the two panels differ.}
\label{fig:q}
\end{figure}

Table~\ref{tab:sign} gives the contributions of different scattering processes to $\lambda$ for the calculated gap. We number the spin-degenerate bands by increasing energy. The gap has opposite average signs on bands 54 and 55, the two bands with the largest weight at the Fermi level. For $d=2.548$~\AA{}, scattering between these two bands contributes $+0.608$ and scattering within single bands contributes $-0.495$. The eigenvalue of 0.122 is the remainder of two contributions that are each four to five times larger. In the relaxed structure the same two contributions are $+0.038$ and $-0.023$.

The partition by momentum shows where the two dimer patterns act. In the region $\cube$ around the zone center the staggered fluctuations favor the gap, by $+0.040$ for the longer bond. The in-phase fluctuations in the same region oppose it by $-0.087$, so that this region reduces $\lambda$ in both structures. The positive contribution of the staggered pattern comes from nonzero transfers, where it couples states of the two bands. Most of the pairing arises outside $\cube$, from interband scattering at larger momentum transfers (Fig.~\ref{fig:q}). The mass renormalization produced by the same interaction is modest. The average of $Z$ over the Fermi surface at the lowest Matsubara frequency is 1.025 for the relaxed structure and 1.177 for the longer bond.

\subsection{Staggered fluctuations alone}
The proposals of Refs.~\onlinecite{radevych} and \onlinecite{qiao} concern the staggered mode. An isolated mode may favor a different gap, so the first row of Table~\ref{tab:sign} is not its eigenvalue. We therefore repeated the calculation with $\matP_A\bchi\matP_A$ in $\cube$ as the only interaction, solving Eqs.~\eqref{Z} and \eqref{gap} again. At 14~K the leading eigenvalues are 0.018 and 0.067 for the two structures. Extending the staggered projection over the whole zone with the weight $\cos^2(\pi q_b)\cos^2(\pi q_c)$, which suppresses it at the zone faces, gives 0.058 and 0.265.

For the projection restricted to $\cube$ an upper estimate holds for any gap symmetry. On the imaginary axis $0\le L_{ij}(\nu)\le L_{ij}(0)$. Taking the absolute value of every scattering term, setting $Z=1$, and summing over all fermion frequencies gives the positive matrix
\begin{equation}
 B_{ij}=\frac{L_{ij}(0)}{N_k}
 \left\langle\frac{\tanh(\xi_j/2t)}{2\xi_j}\right\rangle ,
 \label{bound}
\end{equation}
where the brackets denote the Gaussian average used in $D_{jm}$. For any positive vector $u$, $|\lambda|\le\max_i(Bu)_i/u_i$. With all 96 bands and $u$ improved by iteration, the upper values at 14~K are 0.041 and 0.128.

\subsection{Interaction required for a transition}
We also increased $I$ beyond the field-derived value, in both the susceptibility and the vertices [Fig.~\ref{fig:lambda}(b)]. For the relaxed structure $\lambda(14~\mathrm{K})$ reaches 0.99 at $I/\ic=0.990$. For the longer bond it is 0.71 at $I/\ic=0.995$. A superconducting transition at 14~K thus requires an interaction within about 1\% of the value at which the paramagnetic state becomes unstable, compared with the calculated $I/\ic$ of 0.56 and 0.79. Close to $\ic$ a few momenta dominate the sum, and the mesh is too coarse to give a precise critical value. The instability approached in this way is at a finite wave vector.

\section{Discussion}
Our calculation agrees with Ref.~\onlinecite{radevych} on two points. The staggered pattern has the largest static response at the zone center, and the favored state is a singlet whose gap changes sign. It differs on the magnitude. The static staggered response is a property of the occupied Mn--B bands at energies above 1~eV and has little weight at the Fermi surface. With the interaction that PBE itself provides, the staggered mode gives an eigenvalue between 0.02 and 0.27, depending on the structure and on how far the projection is extended in momentum, and the full interaction gives 0.02 to 0.15. The interaction could be larger than in PBE. However, a Hubbard $U$ of 1~eV already produces magnetic order at ambient pressure~\cite{radevych,wang}, where none is observed, and this limits the enhancement that can be assumed.

For \crb{} the proposal~\cite{qiao} rests on the stabilization of the staggered state for $U$ above 3~eV, on a bare staggered susceptibility at $\q=0$ that is 2.2 times the uniform one, and on the ordering of singlet and triplet eigenvalues of a static kernel for the staggered mode. In \mn{} the first two properties are present as well. The threshold $U$ at high pressure is 3.5~eV~\cite{radevych}, and the ratio of the two susceptibilities is 1.4 for the relaxed structure and 1.2 for the longer bond. They coexist with an eigenvalue of order 0.1. These properties therefore do not by themselves indicate a pairing interaction of sufficient strength. We have not calculated \crb{}, and the present results do not determine its eigenvalue. Three steps of the test made here remain for that compound. The first is the division of the staggered response into its Fermi-surface and interband parts, which shows how much of it is available at low energy. The second is the determination of the interaction from the self-consistent field response, which replaces the free coupling and Stoner parameter. The third is a gap equation that retains the in-phase fluctuations and the frequency dependence. In \mn{} the in-phase fluctuations near the zone center are the largest term opposing the singlet gap, and they are absent from a kernel built on the staggered mode alone.

For \mn{} the comparison with phonons is direct at $V=5.89$~\AA$^3$ per atom and $d=2.548$~\AA. The electron--phonon interaction gives $\lph=0.63$ and an Allen--Dynes estimate of 14.3~K for a measured $\tc$ of 11.4~K~\cite{wang}, whereas the magnetic eigenvalue at 11.4~K is 0.13. The two mechanisms are not independent. For a gap of one sign the spin interaction is repulsive in every scattering process and reduces $\tc$~\cite{berk}. The corresponding renormalization, $Z-1=0.18$ for the longer bond and 0.03 for the relaxed structure, is not negligible compared with $\lph$ in the first case. A solution of the gap equation with both interactions is needed to determine the net effect, which depends on the signs of the phonon-induced gap on the states connected by the spin interaction.

The principal approximation of this work is the local interaction. Equation~\eqref{field} fixes one static projection, and we use this value at every momentum and frequency and at both vertices. A uniform field gives $I_F=1.261$~eV for the relaxed structure, compared with $I_A=1.135$~eV. With an interaction matrix that reproduces both values, the leading state of the relaxed structure changes from $A_g$ to the triplet $B_u$ with $\lambda=0.024$ at 14~K. The symmetry of the leading state is therefore not established for that structure, where the $A_g$ and $B_u$ eigenvalues are 0.022 and 0.019 for the common interaction. The magnitude is not affected. Charge fluctuations, an instantaneous Coulomb repulsion, and phonons are omitted, and the second structure matches Ref.~\onlinecite{wang} only in $V$ and $d$.

\section{Conclusions}
We have estimated the pairing strength of spin fluctuations in compressed \mn{} with an interaction obtained from the PBE response to a staggered field. The leading eigenvalue of the linearized gap equation at 14~K is 0.02 for the relaxed structure and 0.12 for a structure with a longer Mn--Mn bond. At 1~K the values are 0.03 and 0.19. The altermagnetic pattern has the largest static response at the zone center, but this response comes mainly from interband transitions above 1~eV. The low-energy fluctuations near the zone center are predominantly in phase and oppose the sign-changing singlet gap, and the net pairing arises from interband scattering at larger momentum transfers. A transition at 14~K would require an interaction within about 1\% of the magnetic instability. Spin fluctuations alone therefore do not account for the superconductivity of \mn{}. This supports the electron--phonon interaction, evaluated for the measured range of Mn--Mn distances~\cite{wang}, as the origin of the pairing. How much the spin fluctuations reduce the phonon-induced $\tc$ remains to be calculated. For \crb{} the same three quantities, the low-energy part of the staggered response, the interaction, and the contribution of the in-phase fluctuations, decide whether the proposed mechanism is strong enough.

\begin{acknowledgments}
% Funding for the work at Xiamen University to be added.
Work at Ames National Laboratory was supported by the U.S. Department of Energy, Office of Science, Basic Energy Sciences, Materials Sciences and Engineering Division. Ames National Laboratory is operated for the U.S. Department of Energy by Iowa State University under Contract No.~DE-AC02-07CH11358.
\end{acknowledgments}

\end{document}